\documentclass[prl,twocolumn,showpacs,longbibliography]{revtex4-2}%,twocolumn

\usepackage{graphicx}
\usepackage{amssymb}
\usepackage{amsmath}
\usepackage{bm}

\newcommand{\Eq}[1]{Eq.~(\ref{eq:#1})}
\newcommand{\Eqs}[2]{Eqs.~(\ref{eq:#1}) and~(\ref{eq:#2})}
\newcommand{\f}{\mathbf{f}}
\newcommand{\Fig}[1]{Fig.~\ref{fig:#1}}

\newcommand{\REF}[1]{Ref.~\cite{#1}}

\newcommand{\rr}{\mathbf{r}}
\renewcommand{\v}{\mathbf{v}}
\newcommand{\expt}[1]{\left< #1\right>}
\newcommand{\gdot}{\dot{\gamma}}

\newcommand{\var}[1]{\mathrm{var}[#1]}

\newcommand{\V}{{\cal V}}

\newcommand{\skippa}[1]{}
\newcommand{\tp}{\tilde p}
\newcommand{\tsigma}{\tilde\sigma}
\newcommand{\ts}{\tilde s}

\begin{document}
\title{Correlations, fluctuations and order parameter in shear driven jamming}

\author{Peter Olsson}
\email{Peter.Olsson@tp.umu.se}

\affiliation{Department of Physics, Ume\aa\ University, 
  901 87 Ume\aa, Sweden}

\date{\today}   

\begin{abstract}
  We perform numerical simulations of athermally sheared bidisperse frictionless disks in
  two dimensions to determine fluctuations and spatial correlations of both pressure,
  shear stress, and dissipation. We approach the jamming point by decreasing the shear
  strain rate, $\gdot$, at the jamming density, $\phi_J$.  From careful analyses we
  extract a single diverging length scale from the pressure correlations and two different
  diverging length scales from the shear stress correlations, and note that these two
  length scales behave similarly to $\xi$ and $\ell$ from the velocity correlations in
  [Olsson and Teitel, Phys. Rev. E, \textbf{102}, 042906 (2020)]. The behavior of the
  fluctuations of pressure and shear stress do however give reason for concern, as they
  are difficult to reconcile with expectations from scaling. This difficulty is however
  resolved by instead focusing on the dissipation and its fluctuations, and leads us to
  suggest the dissipation as a candidate for order parameter in shear-driven jamming.
\end{abstract}

\maketitle

\paragraph*{Introduction}
Fluctuations and correlations are key concepts in critical phenomena and it was the focus
on fluctuations that historically led to a breakthrough in the understanding of critical
phenomena \cite{Wilson:rmp82}. As the critical point is approached the fluctuations in the
properties of the microscopic entities that make up the system become correlated over
larger distances---the correlation length diverges---and related to this phenomenon is the
abrupt change of the order parameter.

The jamming transition \cite{Liu_Nagel} is understood to be an example of a critical
phenomenon---though perhaps an unusual one \cite{Silbert_Liu_Nagel:2005,
  Olsson:jam-slow-fast}. The jamming transition has been studied extensively both
experimentally and in simulations, but a complication is due to the fact that this is a
zero-temperature phenomenon, which means that the system is not by itself exploring phase
space and that the behavior of a system will be history dependent. One way to handle that
situation is to generate many different configurations from scratch
\cite{OHern_Silbert_Liu_Nagel:2003, Wyart_Witten:2005, Chaudhuri_Berthier_Sastry,
  Vagberg_OT:protocol}---either by letting the particles move to relax the system's energy
or by gradually changing the size of the simulation cell. Another method is to generate
configurations one from the another, e.g.\ by constantly shearing the simulation cell,
so-called shear-driven jamming \cite{Durian:1995, Olsson_Teitel:jamming, Hatano:2008,
  Hatano:2009, Otsuki_Hayakawa:2009b, Heussinger_Barrat:2009,
  Heussinger_Chaudhuri_Barrat-Softmatter, Hatano:2010, Olsson_Teitel:gdot-scale,
  Vagberg_Olsson_Teitel:CDn, Olsson_Teitel:jam-HB}. In spite of quite some work on
shear-driven jamming there is no agreement on the order parameter, and in the literature
there are a number of different definitions of the correlation lengths both for isotropic
jamming \cite{Silbert_Liu_Nagel:2005,Wyart_Nagel_Witten:2005,Hexner:2018} and for sheared
systems
\cite{Heussinger_Barrat:2009,Heussinger_Berthier_Barrat:2010,During-Lerner-Wyart:2014}.  A
recent finding \cite{Olsson_Teitel:jam-xi-ell} is the existence of two different
characteristic lengths, $\xi$, $\ell$, respectively from the rotation and the divergence
of the velocity fluctuations, which are found to diverge differently as criticality is
approached. Since pressure and shear stress are central quantities in this model, the
behavior of the spatial correlations of these quantities would seem to be obvious
questions for inquiry, but these correlations have never been carefully examined.

In the present paper we study both pressure, shear stress, and dissipation and analyze
both the fluctations in the global quantities and the spatial correlations of the local
quantities and show that they involve the same lengths, $\xi$ and $\ell$ obtained from the
velocity correlations \cite{Olsson_Teitel:jam-xi-ell}. As found before
\cite{Olsson_Teitel:jam-xi-ell} the pressure equivalent of the shear
viscosity$, \eta_p\equiv p/\gdot$, appears to be controlled by $\xi$, but we here make the
observation that the \emph{fluctuations} of $\eta_p$ and $\eta$ are instead controlled by
$\ell$. Though this is difficult to reconcile with scaling, we note that this difficulty
is absent when instead focusing on dissipation, since the size of the fluctuations of the
dissipation, rather remarkably, does scale with $\xi$. This therefore suggests to focus on
dissipation when attempting detailed studies of shear-driven jamming as a critical
phenomenon.

\paragraph*{Model}
We simulate a bidisperse collection of particles in 2D with equal number of particles of
two different sizes. The small particles have diameter $d_s=1$ and the size ratio is
$d_b/d_s=1.4$ \cite{OHern_Silbert_Liu_Nagel:2003}. For particles in contact we define the
relative overlap $\delta_{ij}=1-r_{ij}/d_{ij}$ where $r_{ij}$ is the distance between
particles $i$ and $j$ and $d_{ij}$ is the sum of their radii. The contact interaction is
from the potential energy $V_p(r_{ij}) = \epsilon \delta^2_{ij}/2$; we take
$\epsilon=1$. The force on particle $j$ from particle $i$ is
$\f^\mathrm{el}_{ij} = -\nabla_j V_p(r_{ij})$, which gives
$f^\mathrm{el}_{ij}=\epsilon\delta_{ij}/d_{ij}$. We do shearing simulations with a
time-dependent shear strain $\gamma=\gdot t$ and Lees-Edwards boundary conditions
\cite{Evans_Morriss} on a system with volume $V=L\times L$.  We use the dissipative force
$\f^\mathrm{dis}_i=-k_d\v_i$, with the nonaffine velocity
$\v_i = \v^\mathrm{tot}_i - y_i\gdot\hat x$, and simulate with overdamped dynamics,
$\f^\mathrm{el}_i + \f^\mathrm{dis}_i= 0$, which becomes $\v_i = \f^\mathrm{el}_i/k_d$. We
take $k_d=1$ and the unit of time $\tau_0=d_s^2k_d/\epsilon=1$. The density is essentially
the fraction of the volume that is covered by particles, $\phi=\pi(d_s^2+d_b^2)N/2V$; the
jamming density is $\phi_J\approx0.8434$ \cite{Heussinger_Barrat:2009,
  Olsson_Teitel:gdot-scale, Rahbari_Vollmer_Park, Olsson:jam-slow-fast}.

\paragraph*{Correlation lengths from velocity correlations}
\REF{Olsson_Teitel:jam-xi-ell} reported direct measurements of two different correlation
lengths, $\xi$, $\ell$, illustrated in the Supplemental Material (SM), that diverge
differently at the approach to jamming, $\xi(\phi,\gdot\to0) \sim (\phi_J-\phi)^{-\nu}$,
and $\ell(\phi,\gdot\to0) \sim (\phi_J-\phi)^{-\nu'}$.
From the scaling assumption \cite{Olsson_Teitel:jamming, Vagberg_Olsson_Teitel:CDn} this
translates into a certain shear-rate dependence at $\phi_J$,
\begin{subequations}
  \label{eq:xi-ell}
\begin{eqnarray}
  \label{eq:xi-div-z}
  \xi(\phi_J,\gdot) & \sim & \gdot^{-1/z},\\
  \label{eq:ell-div-z}
  \ell(\phi_J,\gdot) & \sim & \gdot^{-1/z'},
\end{eqnarray}
\end{subequations}
with $1/z=0.270\pm0.007$ and $1/z'=0.415\pm0.016$ \cite{Olsson_Teitel:jam-xi-ell}.
Together with $1/z\nu=0.26\pm0.02$ and $z\nu=z'\nu'$ \cite{Olsson_Teitel:gdot-scale} this gave
$\nu=1.04\pm0.08$ and $\nu'=1.60\pm0.14$ for $\xi$ and $\ell$, respectively.

\paragraph*{Measured quantities}
For configuration $\mu$, the microscopic stress tensor for particle $i$ is
\cite{Henkes_OHern_Chakraborty}
\begin{equation}
  \label{eq:Sigma}
  \mathbf{\Sigma}^\mu_i = \sum_j \mathbf{d}^\mu_{ij} \otimes\mathbf{F}^\mu_{ij},
\end{equation}
where $\mathbf{d}^\mu_{ij}$ is the vector from the center of particle $i$ to the point of
contact with particle $j$, $\mathbf{F}^\mu_{ij}$ is the elastic force on $j$ from particle
$i$, and the sum is over all particles, $j$, in contact with $i$. We calculate the Voronoi
volume, $\V^\mu_i$, of each particle with the radical Voronoi analysis. We let tilde
denote local pressure and shear stress and determine
\begin{subequations}
  \begin{eqnarray}
    \label{eq:pi}
    \tp^\mu_i & = & \frac{1}{\V^\mu_i} \frac 1 2 \mathrm{Tr}[\mathbf{\Sigma}^\mu_i],\\
    \label{eq:sigmai}
    \tsigma^\mu_i & = & -\frac{1}{\V^\mu_i} \Sigma^\mu_{xy,i}.
  \end{eqnarray}
\end{subequations}
To define these quantities on the continuum we take $\tp^\mu(\rr)=\tp^\mu_i$ for
$\rr\in\V^\mu_i$, and similarly for $\tsigma^\mu(\rr)$, and note that we then get back the
usual expression for pressure of a single configuration,
\begin{equation}
  \label{eq:p_and_pi}
  p^\mu=\frac 1 V \int d\rr\; \tp^\mu(\rr) = \frac{1}{V}\sum_i \tp_i^\mu\V^\mu_i = \frac 1 {2V}\sum_i
  \mathrm{Tr}[\mathbf{\Sigma}^\mu_i].
\end{equation}
We have $p=\expt{p^\mu}$, $\sigma=\expt{\sigma^\mu}$ where $\expt{\cdots}$ signifies
average over configurations. Note that the variance of the local pressure
$\var\tp = \expt{\frac 1 V \int d\rr\; (\tp^\mu(\rr)-p)^2}$, is independent of volume
whereas the variance of the global quantity is
$\var{p^\mu} \equiv \expt{(p^\mu-p)^2}\sim 1/V$, from elementary statistics, provided that
the correlation length is small compared to the size of the system.

Our third quantity of study is the dissipated energy, more precisely the dissipated energy
per unit shear and unit area, which for particle $i$ in configuration $\mu$ is given by
$\ts_i^\mu=k_d(v^\mu_i)^2/\V^\mu_i\gdot$, where $v_i^\mu$ is the non-affine velocity of
particle $i$. The prefactors are chosen to give $s=\sigma$ (for averages over
configurations), which follows from power balance, $V\sigma\gdot = Nk_d \expt{v^2}$
\cite{Ono_Tewari_Langer_Liu}. In spite of this equality of the averages both the
fluctuations, $\var{s^\mu}$, and the correlations of $\ts^\mu(\rr)$ are very different
from those obtained from $\sigma^\mu$.

\paragraph*{Correlation functions}
Several papers have determined stress correlations in Fourier space for static systems
\cite{Henkes_Chakraborty:2009}. Since the set of wave vectors consistent with the
Lees-Edwards boundary conditions used in shearing simulations are different for different
values of the shear variable $\gamma$ \cite{WKM_Teitel:2017}, such analyses become
difficult for shearing systems and we therefore instead examine the stress correlations in
terms of the real space distance.  With $\delta \tp(\rr)\equiv\tp(\rr)-p$ the pressure
correlation function is defined by
\begin{equation}
  \label{eq:Cdef}
  C(\rr) = \expt{\frac 1 V \int d\rr'\; \delta \tp^\mu(\rr')\; \delta \tp^\mu(\rr'+\rr)}.
\end{equation}
We note that $C(0)\equiv\var\tp$.

There are two different ways to examine the approach to jamming in shear-driven jamming:
The first and conceptually simplest is to examine the behavior in the hard disk limit,
which in our simulations is obtained by doing the simulations at sufficiently small
$\gdot$ that the particle overlaps become (almost) negligible, and examine how things
change as $\phi\to\phi_J$. The second approach is to fix $\phi=\phi_J$ and study the
behavior as $\gdot$ decreases. From scaling ideas \cite{Vagberg_Olsson_Teitel:CDn} one
expects these two methods to be related via a common scaling function, and that is also
confirmed in the present analyses, but since the analyses below $\phi_J$ are more
difficult, for several reasons, we defer these analyses to another publication and focus
here on the results obtained at $\phi_J$.

\begin{figure}
  \includegraphics[bb=26 324 532 578, width=6cm]{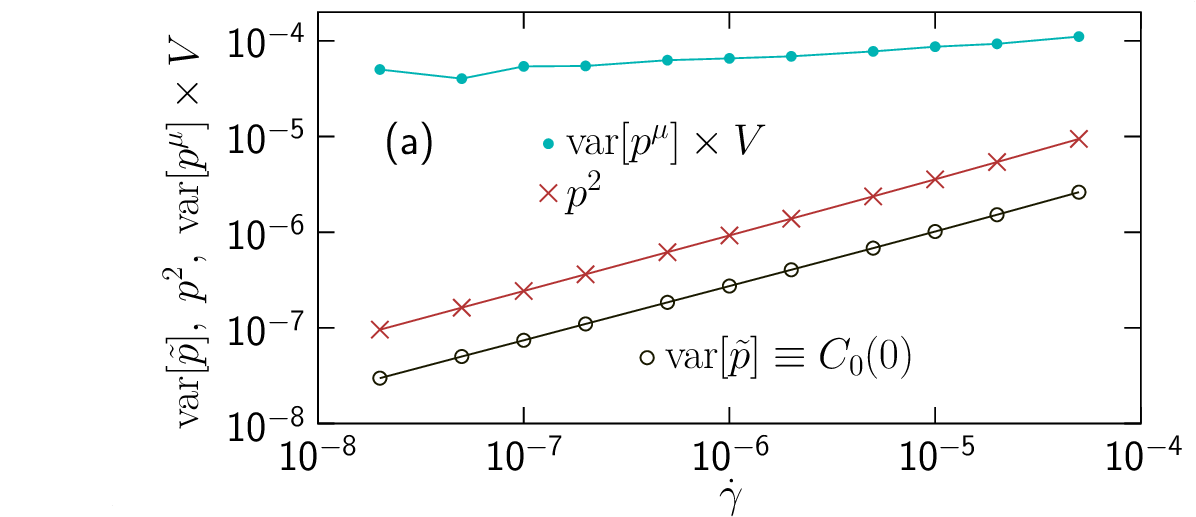}
  \includegraphics[bb=40 328 325 538, width=4.25cm]{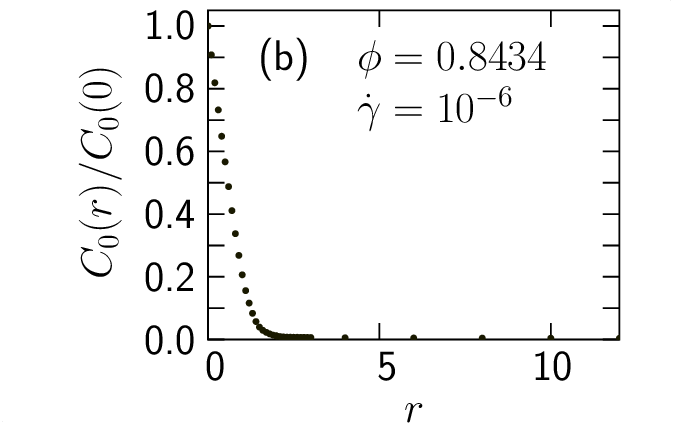}
  \includegraphics[bb=40 328 325 538, width=4.25cm]{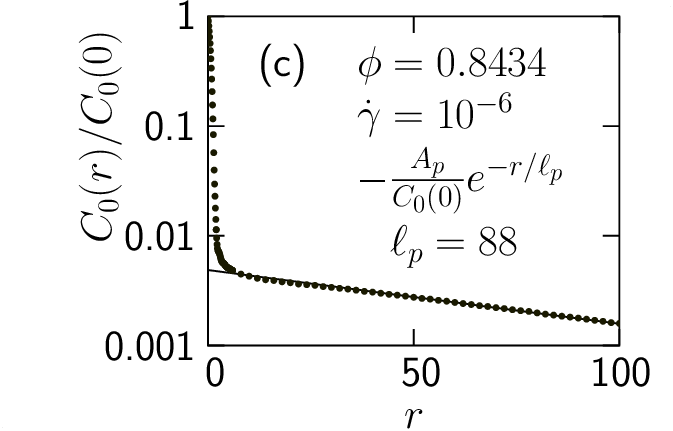}
  \caption{Fluctuations and correlations of pressure. Panel (a) is direct evidence of
    correlations from a comparison of the variance of the local $\tp(\rr)$ with the
    variance of $p^\mu$. (Note also that the variance of the local quantity behaves the
    same as $p^2$.) As shown in panel (b) a quick look at the normalized (angle-averaged)
    correlation function $C_0(r)$ gives the impression that the correlation is
    short-ranged, with a small correlation length $\sim1$. The plot on a log scale, in
    panel (c), however, shows that there is a hidden correlation that decays exponentially
    with the large length $\ell_p=88$.}
  \label{fig:pecorr}
\end{figure}

\paragraph*{Presence of correlations}

With independent random variables $x_i^\mu$ and averages $X^\mu=N^{-1}\sum x_i^\mu$,
elementary statistics gives $\var X\times N=\var x$. The observation in \Fig{pecorr}(a)
that $\var{p^\mu}\times V>\var \tp$, is thus clear evidence for correlations. Furthermore,
if the $x_i$ are correlated with a correlation length $\lambda$ we would have $N/\lambda^d$
independent variables and therefore $\var X\times N=\lambda^d\var x$. The fact that
$\var{p^\mu}\times V/\var \tp$ increases as $\gdot$ decreases therefore shows that the
correlations are growing with decreasing $\gdot$.

The fluctations of the total pressure may be written in terms of the correlation function
as
\begin{equation}
  \label{eq:VvarP}
  \var{p^\mu} \times V = \int d\rr\; C(\rr) = 2\pi\int dr\; r\; C_0(r),
\end{equation}
where $C_0(r)$ is the angle-averaged pressure correlation function. In \Fig{pecorr}(b) we
plot the normalized $C_0(r)$ obtained at $\phi\approx\phi_J$ and shear strain rate
$\gdot=10^{-6}$ and find that it drops quickly towards zero at small $r$, and almost
vanishes already at $r\approx 3$. It is only when plotted on a log scale as in
\Fig{pecorr}(c) that a well defined large correlation length becomes evident and one sees
that the rapid drop is followed by a slow exponential decay. The good statistics is
possible because of the very large number of terms in the calculation of $C_0(r)$, as
described in the SM. We determine the correlation length $\ell_p$ by fitting $C_0(r)$ for
$40\leq r\leq L/2$ to a symmetrized exponentially decaying function,
\begin{equation}
  \label{eq:fit-C0}
  C_0(r) = A_p [e^{-r/\ell_p} + e^{-(L-r)/\ell_p}].
\end{equation}

% plo ltot-voro-aboxes-def.corr-alldir-diffN.plo
\begin{figure}
  \includegraphics[bb=51 328 370 662, width=4.2cm]{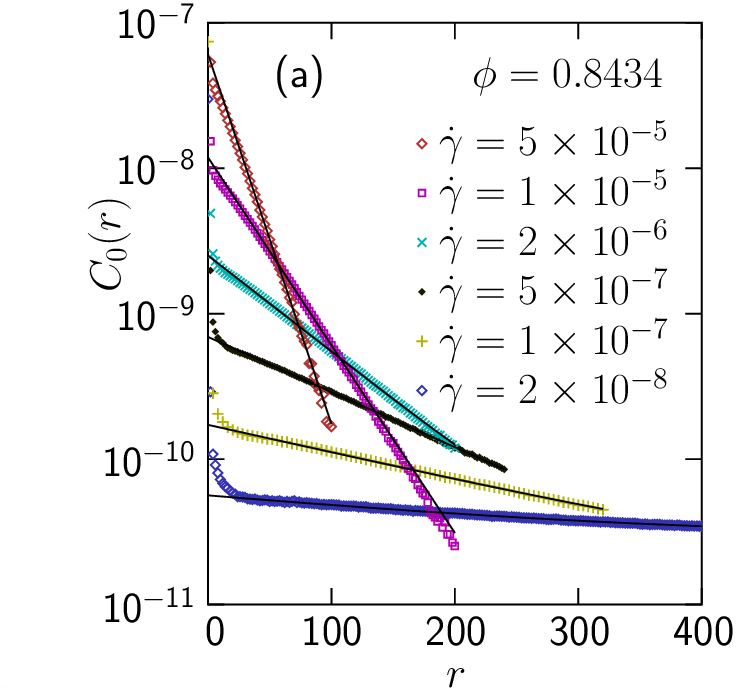}
  \includegraphics[bb=51 328 370 662, width=4.2cm]{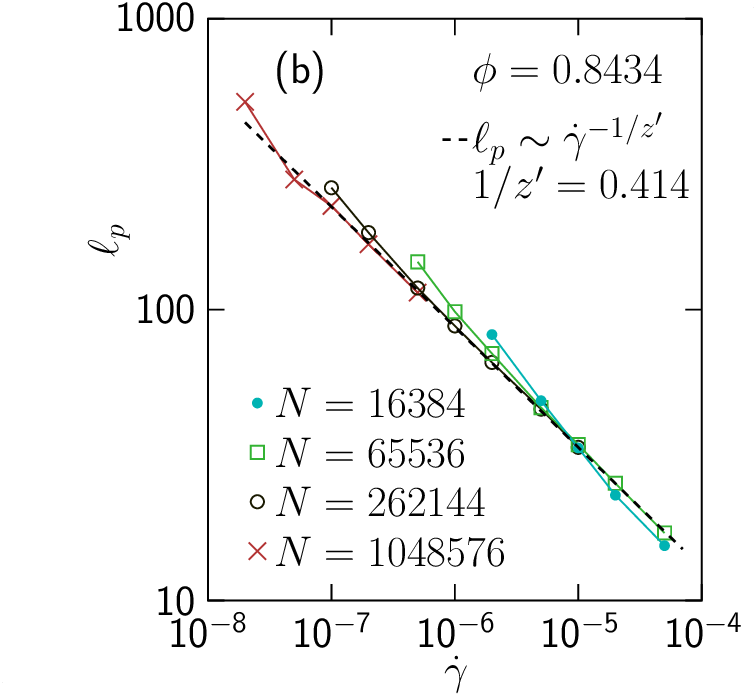}
  \caption{Analyses of the pressure correlation at $\phi=0.8434\approx\phi_J$. Panel (a)
    is the angle-averaged pressure correlation $C_0(r)$ for several different shear strain
    rates; these are the data for the largest $N$. Panels (b) is the length $\ell_p$
    determined by fitting $C_0(r)$ to \Eq{fit-C0}. The length $\ell_p$ is determined from
    correlation functions for a range of system sizes, $N=16384$ through $\approx10^6$,
    and the $\ell_p$ for the largest $N$ is found to diverge algebraically as $\gdot\to0$
    with the exponent $1/z'\approx0.414$.}
  \label{fig:C-alldir}
\end{figure}

It is interesting to note that this hidden correlation has big consequences. At $\phi_J$
and $\gdot=10^{-6}$ the solid and open circles in \Fig{pecorr}(a) give
$\var{p^\mu}\times V/C_0(0)\approx 240$. To illustrate how the weak correlations of
\Fig{pecorr}(c) can bring about such a big effect we do a simple calculation where we
neglect the big $C_0(r)$ at small $r$ and use $C_0(r)=A_p e^{-r/\ell_p}$, with
$A_p/C_0(0)=0.00487$ and $\ell_p=88$---the line in \Fig{pecorr}(c)---and \Eq{VvarP} then
gives $\var{p^\mu} \times V=2\pi A_p \ell_p^2 \approx 237\;C_0(0)$---just slightly smaller
than $240\;C_0(0)$ found above.

\paragraph*{Pressure correlations at $\phi_J$ for different $\gdot$}

In critical phenomena one expects the correlation length to diverge as criticality is
approached, $\gdot\to0$ \cite{Olsson_Teitel:jamming}, and in \Fig{C-alldir}(a) we
therefore show $C_0(r)$ for several small $\gdot$ at $\phi\approx\phi_J$. It is found that
the exponential decay holds across a wide interval in $r$ for each data set, and we
determine $\ell_p$ by fitting to \Eq{fit-C0}. Because of the big $\ell_p$ for the lower
$\gdot$ one needs to make use of $C_0(r)$ from quite large systems to avoid finite size
effects. The finite size dependence is shown in \Fig{C-alldir}(b) which gives $\ell_p$
versus $\gdot$ for different numbers of particles, $N=16384$ through 1048576, which at
$\phi=0.8434$ corresponds to $L\approx 150$ through 1202. To determine the divergence of
$\ell_p$ we fit $\ell_p$ for $\gdot\geq 10^{-7}$ for the biggest $N$ to \Eq{ell-div-z} and
find $1/z'= 0.414\pm0.003$. This is in excellent agreement with the earlier result for
$\ell$ \cite{Olsson_Teitel:jam-xi-ell}, and therefore suggests that these two correlations
probe the same length in different ways.
% More precise for 1/z': 0.41356\pm 0.002229

% plo ltot-voro-aboxes-def.corr-alldir+s2-xi-ell.plo
\begin{figure}
  \includegraphics[bb=51 328 374 665, width=4.25cm]{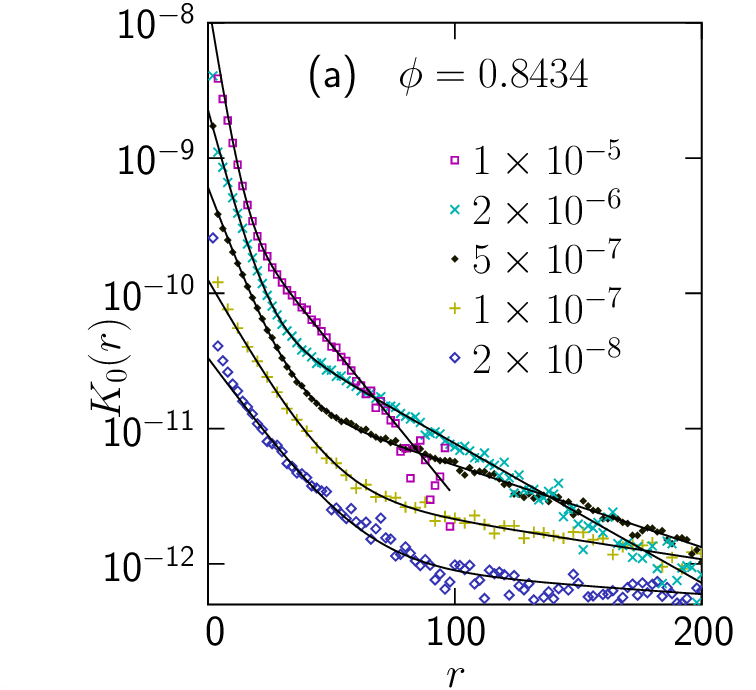}
  \includegraphics[bb=51 328 374 665, width=4.25cm]{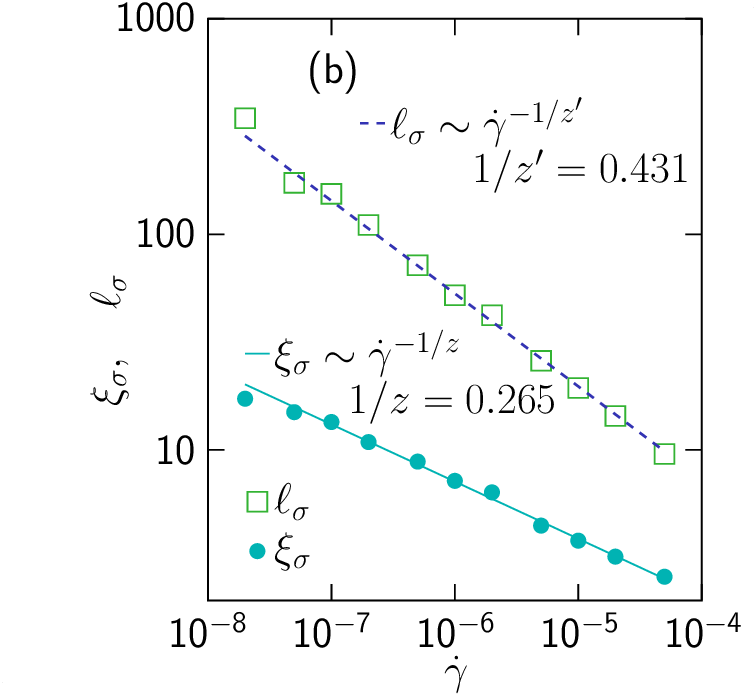}
  \caption{Shear stress correlations. Panel (a) shows the angle-averaged shear stress
    correlation, $K_0(r)$, at $\phi\approx\phi_J$ and some different $\gdot$ together with
    fitting curves from \Eq{fit-K0}. Panel (b) shows the two length scales from the
    fitting of $K_0(r)$ that gives the exponents $1/z=0.265$ and $1/z'=0.431$.}
  \label{fig:secorr-alldir}
\end{figure}

\paragraph*{Shear stress correlations at $\phi_J$}

The shear stress correlations, $K(\rr)$, are determined from
$\delta\tsigma^\mu(\rr)\equiv\tsigma^\mu(\rr)-\sigma$, similarly to \Eq{Cdef} and it turns
out that $K(\rr)$, as shown in the SM, has a complicated directional dependence, similar
to the shear stress correlations found in static packings \cite{Henkes_Chakraborty:2009};
the SM also comments on the change in behavior with distance \cite{Nicolas:rmp:2018,
  Benoist:2025}. \Fig{secorr-alldir}(a) shows the angle-averaged $K_0(r)$ at
$\phi\approx\phi_J$ and a few different $\gdot$ and since the data give evidence for
different behaviors at small and big $r$ we fit to the sum of two exponentially decaying
functions, where the one with the bigger length is symmetrized,
\begin{equation}
  \label{eq:fit-K0}
  K_0(r) = A_\sigma [e^{-r/\ell_\sigma} + e^{-(L-r)/\ell_\sigma}] +
  B_\sigma e^{-r/\xi_\sigma}.
\end{equation}
\Fig{secorr-alldir}(b) shows the lengths $\xi_\sigma$ and $\ell_\sigma$ at $\phi_J$ versus
$\gdot$. Additional figures are given in the SM. From fitting the lengths to
\Eqs{xi-div-z}{ell-div-z} we obtain $1/z=0.265\pm0.009$ and $1/z'=0.431\pm0.017$ in
excellent agreement with $1/z=0.270\pm0.007$ and $1/z'=0.415\pm0.016$ from the velocity
correlations \cite{Olsson_Teitel:jam-xi-ell}.  For the shear strain rate, $\gdot=10^{-6}$,
we find $\xi_\sigma=7.2$, $\ell_\sigma=52$, which may be compared with $\xi=12.7$,
$\ell=94$ and $\ell_p=88$.

\paragraph*{Viscosity fluctuations}

\begin{figure}
  % plo vareta-ellp-xi-again.plo
  \includegraphics[bb=51 323 532 532, width=7cm]{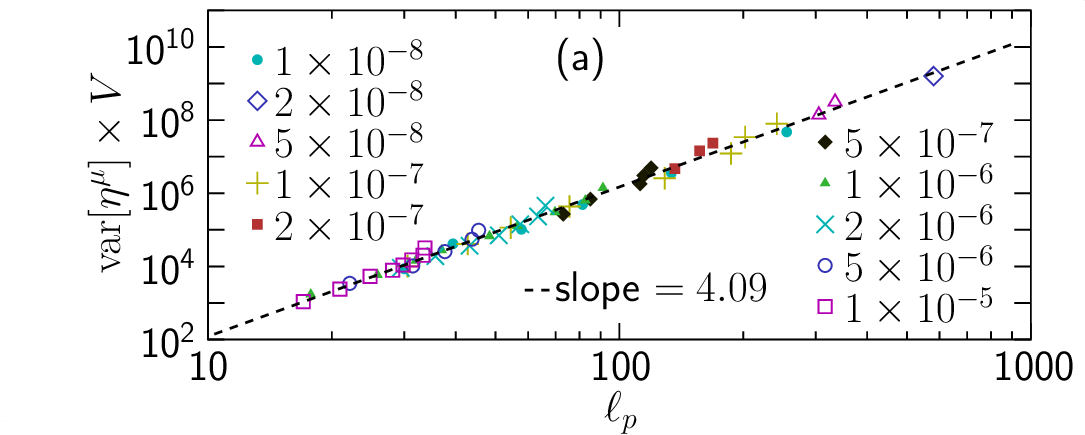}
  % plo Diss-vars-xi-ellp.plo
  \includegraphics[bb=51 323 532 532, width=7cm]{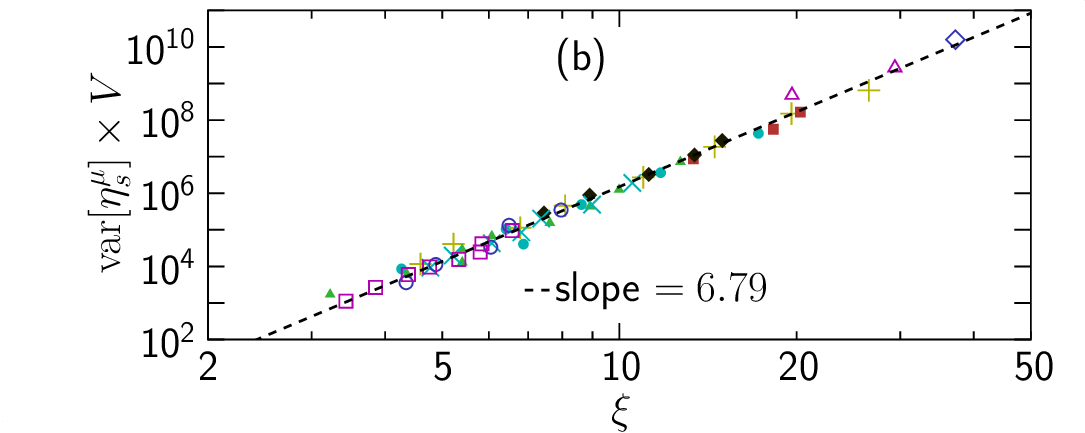}
  \caption{Fluctuations of viscosity and dissipation at $0.824\leq\phi\leq0.8434$ and
    different $\gdot$.  Panel (a) shows that the variance of $\eta^\mu$ (trivially scaled
    by $V$) is controlled by the length $\ell_p$ ($\sim\ell_\sigma$) from the pressure
    correlations. As shown in panel (b) the fluctuations of the similar $\eta_s^\mu$
    instead scale with $\xi$.}
  \label{fig:vareta-vars}
\end{figure}

In critical phenomena one expects that there should be a single length scale that
determines the behavior of all quantities and an obvious question is how that changes when
there are two diverging length scales. It was shown in \REF{Olsson_Teitel:jam-xi-ell} that
it is the correlation length $\xi$ that determines the divergence of
$\eta_p\equiv p/\gdot$, as jamming is approached from below in the liquid phase, and (as
shown in the SM) the same is true for $\eta\equiv\sigma/\gdot$. However,
\Fig{vareta-vars}(a) shows that the \emph{fluctuations} of the same quantity i.e.\
$\var{\eta^\mu}$ are instead governed by $\ell_p$. (We make use of $\ell_p$ rather than
$\ell_\sigma$ since $\ell_p\sim\ell_\sigma$ and $\ell_p$ is determined with higher
precision.) Since the plotted quantity is $=2\pi\int dr\; r K_0(r)$ and $K_0(r)$ decays
with the length $\ell_\sigma\sim\ell_p$, the dependence on $\ell_p$ is not surprising, but
is nevertheless disturbing, as it is difficult to reconcile with ideas from scaling. One
possible conclusion could be that shear-driven jamming doesn't quite fit into the scaling
paradigm, but another alternative is that there is some other quantity than pressure or
shear stress that has nicer properties. We will argue that the dissipation, $s$, is such a
quantity.

\paragraph{Dissipation}
\begin{figure}
  \includegraphics[bb=30 328 532 540, width=7cm]{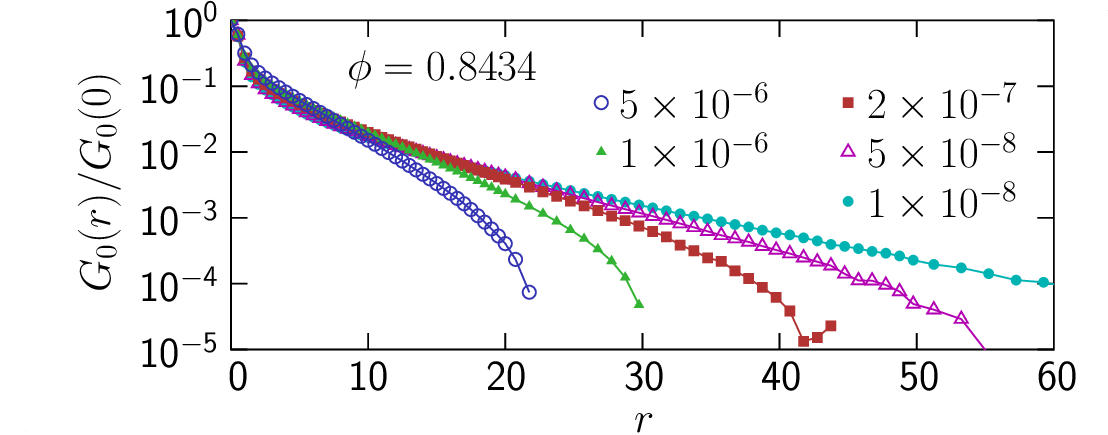}
  \caption{Angle-averaged dissipation correlation, $G_0(r)$, for a few different
    $\gdot$. We note that this quantity is different from both $C_0(r)$ and $K_0(r)$, since
    there is here no sharp drop at small $r$, but rather a smooth decay. These data also
    suggest the existence of a length scale that increases as $\gdot\to0$.}
  \label{fig:G0.norm-r}
\end{figure}
We first note that $\eta_s\equiv s/\gdot$ does scale with $\xi$ since $\eta_s=\eta$, and
$\eta$ scales with $\xi$, as shown in the SM. However, when turning to the
\emph{fluctuations} of $\eta_s$ it appears that they behave differently than the
fluctuations of $\eta$. This is shown in \Fig{vareta-vars}(b) where $\var{\eta_s^\mu}$
(trivially rescaled by the volume) is plotted against $\xi$, and it appears that
$\var{\eta_s^\mu}$ does indeed scale with $\xi$. We thus conclude that the problematic
behavior of the fluctuations of $\eta^\mu$ and $\eta_p^\mu$ is not present for
$\eta_s^\mu$. The reason why this is possible is that power balance, that guarantees
$s=\sigma$, doesn't let us conclude anything about the fluctuations, and we here find
$\var{\eta^\mu}<\var{\eta_s^\mu}$. The different behavior is however at variance with the
intuition from critical phenomena, which makes us expect that it should be possible to use
any quantity for an analysis. Our findings rather seem to suggest that the inner workings at
the transition are directly linked to dissipation, such that that quantity could be the key
to analyzing and understanding shear-driven jamming. As discussed in the SM, the difference
in the fluctuations is a soft particle effect. In the hard disk limit the equality of
$\sigma$ and $s$ holds for each single configuration, $\sigma^\mu=s^\mu$, which implies
that the fluctuations are equal as well.

An obvious further question is the behavior of the correlations of the local dissipation,
$\tilde s(\rr)$. We define $G(\rr)$ from $\delta\tilde s(\rr)$ as in \Eq{Cdef} and
determine the angle-averaged correlation $G_0(r)$ at $\phi_J$ for a few different $\gdot$,
as shown in \Fig{G0.norm-r}. We note that $G_0(r)$ decays smoothly, which is in marked
contrast to the pressure and shear correlations in Figs.~\ref{fig:C-alldir}(a) and
\ref{fig:secorr-alldir}(a), that drop rapidly to low values at small $r$. (It turns out
that this difference persists also in the hard disk limit.) We note that the behavior of
$G_0(r)$ is similar to the expected behavior for the correlations of the order parameter,
$\sim r^{-(d-2+\bar\eta)} e^{-r/\xi_s}$, where $\bar\eta$ is a critical exponent and
$\xi_s$ the correlation length \cite{Chaikin_Lubensky}, but also that it differs, since
the correlation turns negative at a certain distance, which points to the presence of more
terms in the correlation function. The determination of $\bar\eta$ and $\xi_s$ is
therefore difficult, and has to be deferred to a later publication.

\paragraph*{Summary}

Through large scale simulations we extract two different lengths from the pressure and the
shear stress correlations, but also find that the behavior of the fluctuations of these
quantities is difficult to reconcile with expectations from scaling. We then find that
the dissipation---which on the average is directly related to the shear stress but turns
out to have different fluctuations---behaves better and therefore stands forth as a good
candidate for order parameter in shear driven jamming.

\begin{acknowledgments}
  I thank S. Teitel for discussions and many suggestions and L. Berthier and Y.-E. Keta
  for discussions. The computations were enabled by resources provided by the Swedish
  National Infrastructure for Computing (SNIC) at High Performance Computer Center North,
  partially funded by the Swedish Research Council through grant agreement no.\
  2018-05973.
\end{acknowledgments}

\paragraph{Data availability} The data used in these analyses may be obtained from the
author upon reasonable request.

\bibliography{j}
\end{document}

\noindent
\begin{flushleft}
  \begin{large}
    \textbf{Correlations, fluctuations and order parameter in shear driven jamming,\\[0.2cm]
    Peter Olsson}
  \end{large}
\end{flushleft}
\renewcommand{\theequation}{S\arabic{equation}}
\setcounter{equation}{0}
\renewcommand{\thefigure}{S\arabic{figure}}
\setcounter{figure}{0}

\setcounter{secnumdepth}{4}
\setcounter{tocdepth}{4}

\section{Supplemental Material}

In this Supplemental Material e.g.\ ``Fig.~1'' and ``Eq.~(1)'' refer to figures and
equations in the Letter, whereas ``Fig.~S1'' and ``Eq.~(S1)'' denote figures and equations
in the present document.

\tableofcontents

\subsection{Length scales from velocity correlations}

\begin{figure}[b]
  \includegraphics[width=4.2cm]{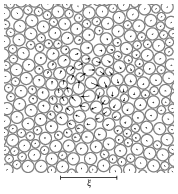}
  \includegraphics[width=4.2cm]{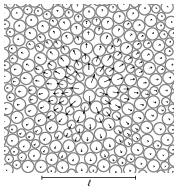}
  \caption{Characteristic lengths in shear-driven jamming. Panel (a) illustrates the
    length $\xi$ which measures the size of fluctuations in the \emph{rotations} of the
    velocity field whereas panel (b) illustrates the length $\ell$ that similarly measures
    the size of fluctuations in the \emph{divergence} of the velocity field. These lengths
    are determined from correlations determined from many configurations; real velocity
    configurations do however not show any easily discernible patterns.}
  \label{fig:vrot-vdiv}
\end{figure}

\REF{Olsson_Teitel:jam-xi-ell} reported direct measurements of correlation lengths from
the spatial decay of a velocity correlation function. The basic quantity was there the
nonaffine particle velocity (there denoted by $\delta\v_i$) which was used to
determine a certain correlation function $g(x)$, which was fit to a symmetrized version of
\begin{equation}
  \label{eq:gx-fit}
  g(x) = A e^{-x/\xi} - B e^{-x/\ell}.
\end{equation}
The analysis led to the conclusion, schematically illustrated in \Fig{vrot-vdiv}, that
$\xi$ measures the size of fluctuations in the \emph{rotation} of the velocity field,
whereas $\ell$ measures the size of fluctuations in the \emph{divergence} of the velocity
field, \cite{Olsson_Teitel:jam-xi-ell}.

\subsection{Shear stress fluctuations at $\phi_J$}

% plo ltot-voro-aboxes-def.corr-alldir-diffN.plo
\begin{figure}
  \includegraphics[bb=26 324 532 578, width=7cm]{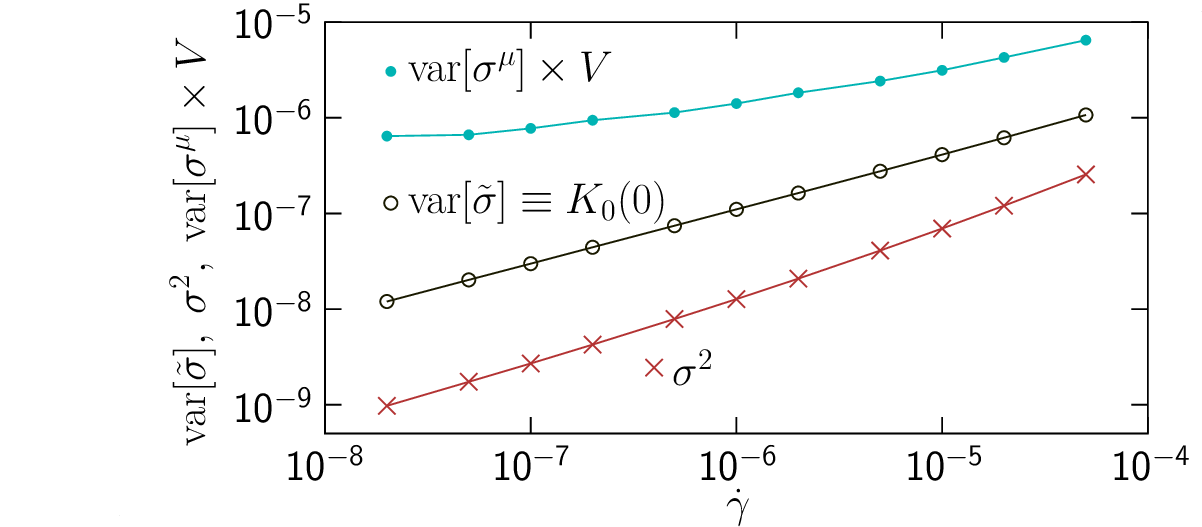}
  \caption{Fluctuations of shear stress. The figure is included to allow for comparisons
    to \Fig{pecorr}(a) and we note that most of the differences follow directly from the
    approximative relation $\sigma\approx0.1p$. The exception is the similar size of
    $\var{\tsigma}$ and $\var{\tp}$ (open circles in both figures), which is discussed in
    \Sec{local-variance}.}
  \label{fig:varsigma-gdot}
\end{figure}

The first figure of the letter, \Fig{pecorr}(a), shows the difference between the local
and global variances of \emph{pressure} as a first evidence of correlations. The same kind
of figure, but now for shear stress, is shown in \Fig{varsigma-gdot}. We note that the
figures are quite similar and that most of the differences between them are direct
consequences of the approximate relation $\sigma\approx0.1p$, which e.g.\ explains why
both $\sigma^2$ and $\var{\sigma^\mu}$ are a factor 100 smaller than the corresponding
quantities from the pressure. There is however an exception in that the variance of local
pressure and local shear stress ($\var\tp$ and $\var\tsigma$, open circles in both
figures) are rather similar. Since the explanation of this finding is outside the main
line of thought of the Letter, it is however deferred to \Sec{local-variance} at the end
of this Supplemental Material.

\subsection{Determinations of $C_0(r)$ and $K_0(r)$}

The definition of $C_0$ is given in \Eq{Cdef} but we here detail the calculations that are
used in practice for the determination of $C_0(r)$ as well as $K_0(r)$.  In practice,
$C_0(r)$, and similarly $K_0(r)$, for a given $r$ are calculated from averages over
configurations, $\mu$, starting points, $\rr'$, and separation angles, i.e.\
\begin{equation}
  \label{eq:C0-use}
  C_0(r) = \frac 1{N_\mathrm{pts}(r)} \sum_\mu \sum_{\rr'} \sum_{\theta_r} \delta \tp^\mu(\rr') \delta
  \tp^\mu(\rr'+\rr_\theta).
\end{equation}
Here $\rr_\theta = r(\cos\theta_r,\sin\theta_r)$ for a given $r$ and for each $\rr'$ the
angle $\theta_r$ is incremented in steps of $2\pi/r$ until $\theta_r>\pi$; when the
summation is aborted and $\theta_r-\pi$ is stored as the initial angle for the next
$\rr'$. This procedure is designed to guarantee an even sampling over the different
directions, which is especially important for the calculation of $K_0(r)$. The number of
terms in the summations are about $N_\mathrm{pts}(r) =r\times10^9$ (i.e.\ more terms for
bigger $r$) from our stored configurations, which gives very high precision in $C_0(r)$
and quite good precision in $K_0(r)$. The worse precision in $K_0(r)$ is a consequence of
the different sign of $K(r,\theta)$ along different directions, as shown below.

We remark that it is possible to determine pressure correlations and thereby $\ell_p$ in
many different ways, but that it is considerably more difficult to arrive at a shear
stress correlation function that allows for the determination of $\xi_\sigma$ and
$\ell_\sigma$. This is so since the correlation along any given
direction---$K(r,\theta_\mathrm{fix})$---behaves very differently from the angle-averaged
$K_0(r)$, and because precise data requires a very large number of terms in the average.

\subsection{$K(r,\theta)$---angular dependence of the shear stress correlations}

% plo ltot-voro-aboxes-def.corr-Kang-cos+s5.plo
\begin{figure}
  \includegraphics[bb=31 322 532 675, width=7cm]{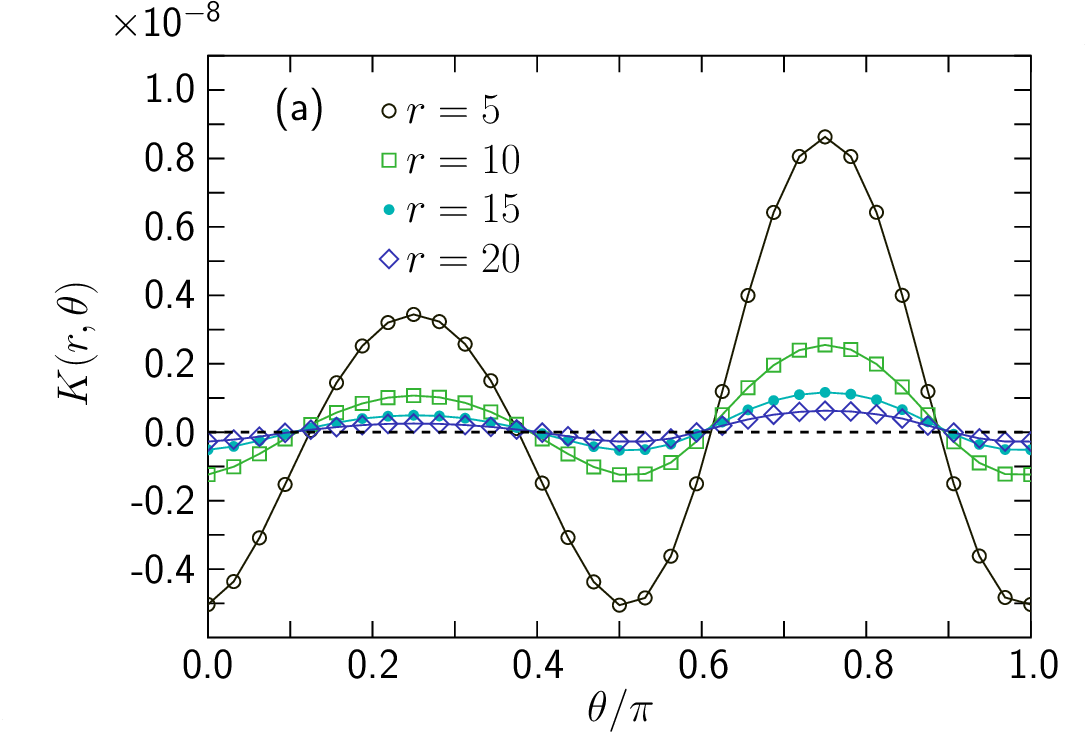}
  \includegraphics[bb=31 322 532 675, width=7cm]{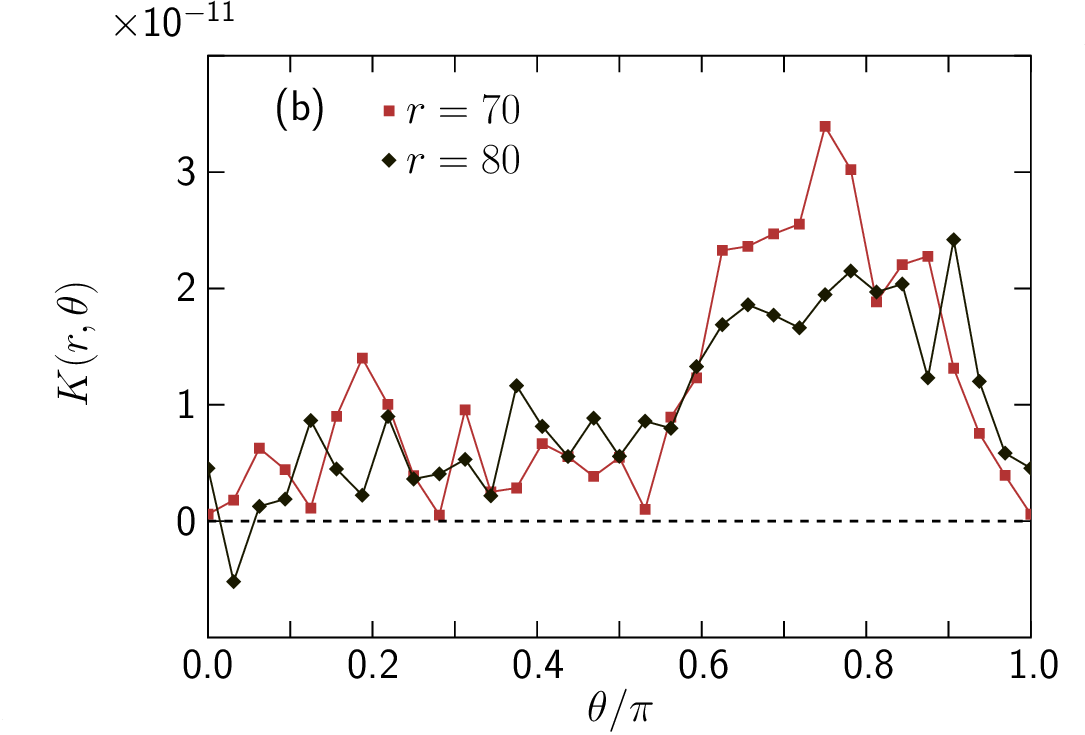}
  \includegraphics[bb=31 322 532 675, width=7cm]{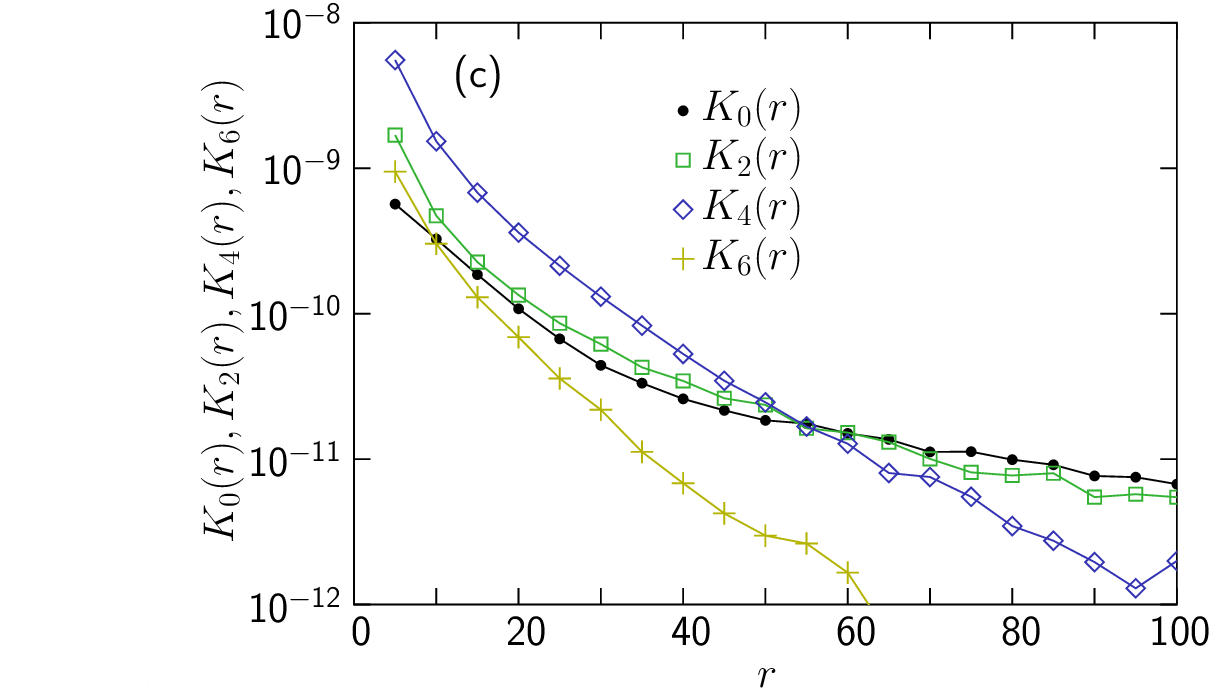}
  \caption{Angular dependence of the shear stress correlations. Panel (a) shows the
    quadropolar symmetry for different $r=5$ through 20 at $\phi=0.8434\approx\phi_J$ and
    $\gdot=10^{-6}$. Panel (b), which is the same quantity for $r=70$, 80 however, shows a
    different behavior where the correlation is always positive, though with different
    strength in different directions and with a broad maximum in the compressive
    direction, $\theta/\pi\approx 3/4$. Another way to describe the same thing is given in
    panel (c) where it is shown that $K_4(r)$, which gives the strength of the quadropolar
    behavior, decreases faster than $K_0(r)$ and $K_2(r)$.}
  \label{fig:Kang}
\end{figure}

The $\theta$ dependence of the shear stress correlation, $K(r,\theta)$, for certain
constant $r=5$ through 20 is shown in \Fig{Kang}(a). It is clear that the shear stress
correlations are complicated with different signs in different directions. The
correlations are negative along the axes and positive along the diagonals, and we note that
this is similar to the shear stress correlations found in static packings
\cite{Henkes_Chakraborty:2009}.

There is a big literature on the propagation of stress in granular packings
\cite{Nicolas:rmp:2018} and we here just comment on the recent finding of stress
isotropization at larger distances \cite{Benoist:2025}, i.e. the finding that the
quadrupolar symmetry goes away or becomes less pronounced at larger
distances. \Fig{Kang}(b), which is the correlations for $r=70$, 80, shows that the negative
correlations disappears, but that there is still a peak along the compressive direction,
$3\pi/4$.

Another way to examine the angular dependence is by expanding $K(r,\theta)$ for constant
$r$ as
\begin{equation}
  \label{eq:K0246810}
  K(r,\theta) = \sum_{m=0}^5 K_{2m}(r) \cos(2m\theta'),
\end{equation}
where the use of $\theta'=\theta-3\pi/4$ simplifies the analysis for symmetry reasons. The
coefficients $K_0$ through $K_6$ are shown in \Fig{Kang}(c).  The quadrupolar symmetry is
here measured by $K_4(r)$ whereas the angular average is given by $K_0(r)$, and we note
that $K_4(r)$ falls off much faster than $K_0(r)$. It is also clear that $K_2(r)$ behaves
similarly to $K_0(r)$, which is consistent with the difference between $K(r,\theta)$ for
$\theta/\pi<0.5$ and $\theta/\pi>0.5$ in \Fig{Kang}(b)

\subsection{Two different length scales from $K_0(r)$}

\begin{figure}
  \includegraphics[bb=31 328 530 665, width=7cm]{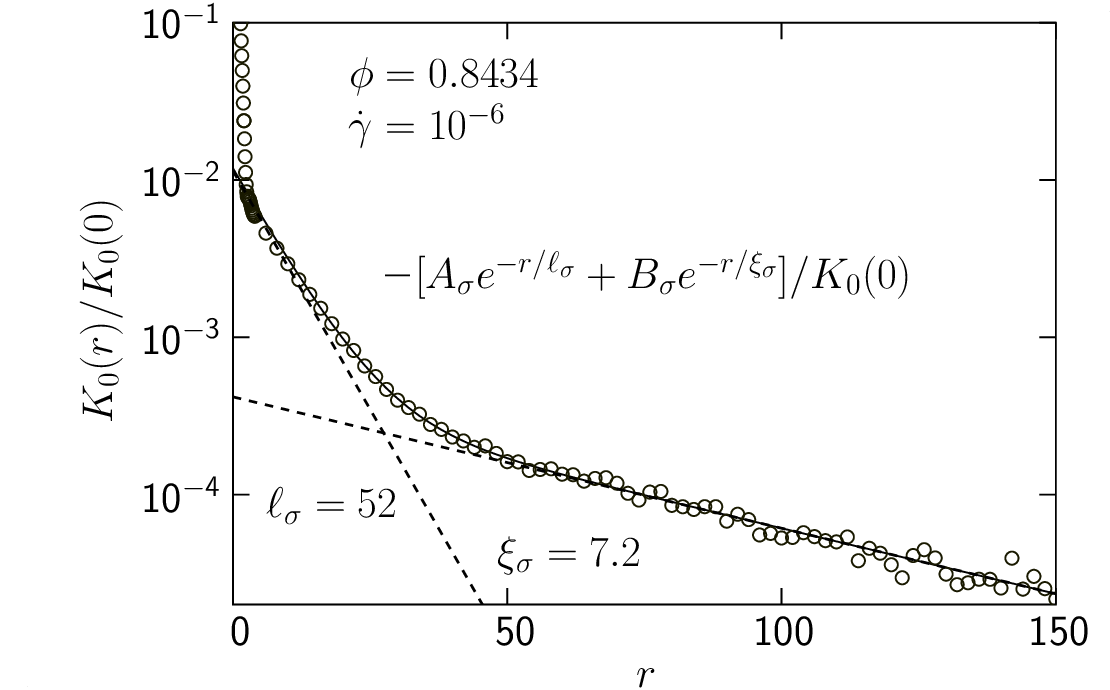}
  \caption{The figure shows the fit of $K_0(r)$ to \Eq{fit-K0} for $\gdot=10^{-6}$. After
    the rapid initial decrease there is an exponential decay with $\xi_\sigma\approx7.2$
    later followed by another exponential decay with $\ell_\sigma\approx 52$.}
  \label{fig:K0-f100}
\end{figure}

\Figure{K0-f100} shows the normalized angle-averaged shear stress correlations for
$\gdot=10^{-6}$ together with the fitting function. We note that there is a rapid initial
decay, similar to the behavior of $C_0(r)/C_0(0)$ in \Fig{pecorr}(c), but also that there
is here strong evidence for two distinct length scales, $\xi_\sigma\approx 7.2$ and
$\ell_\sigma\approx 52$.

\begin{figure}
  \includegraphics[bb=31 322 532 675, width=7cm]{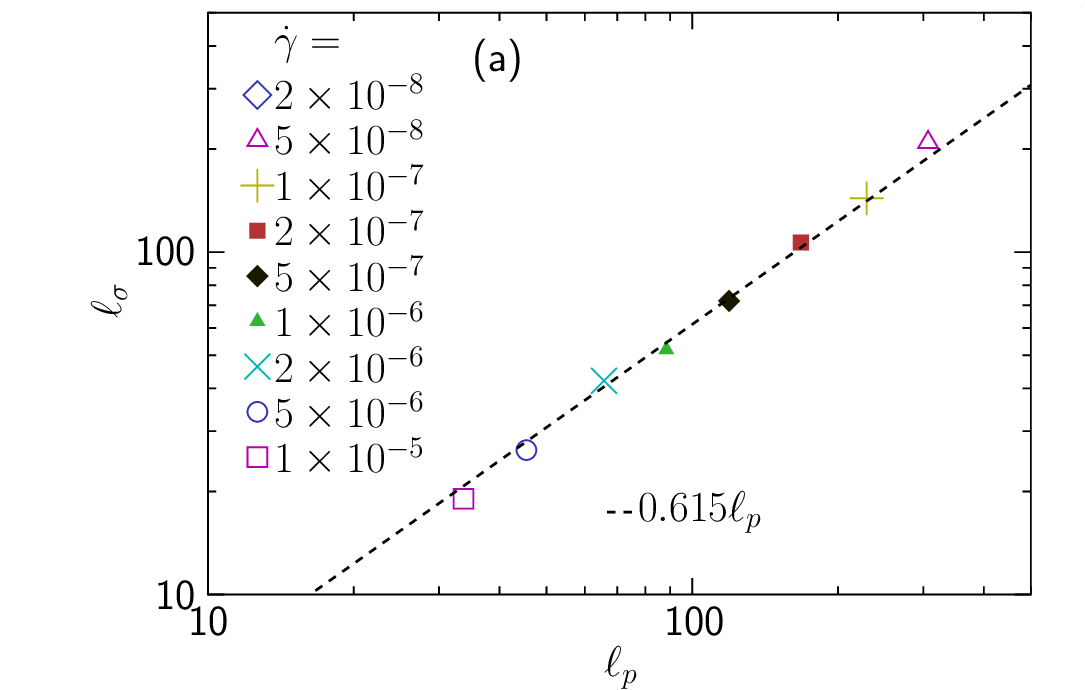}
  \includegraphics[bb=31 322 532 675, width=7cm]{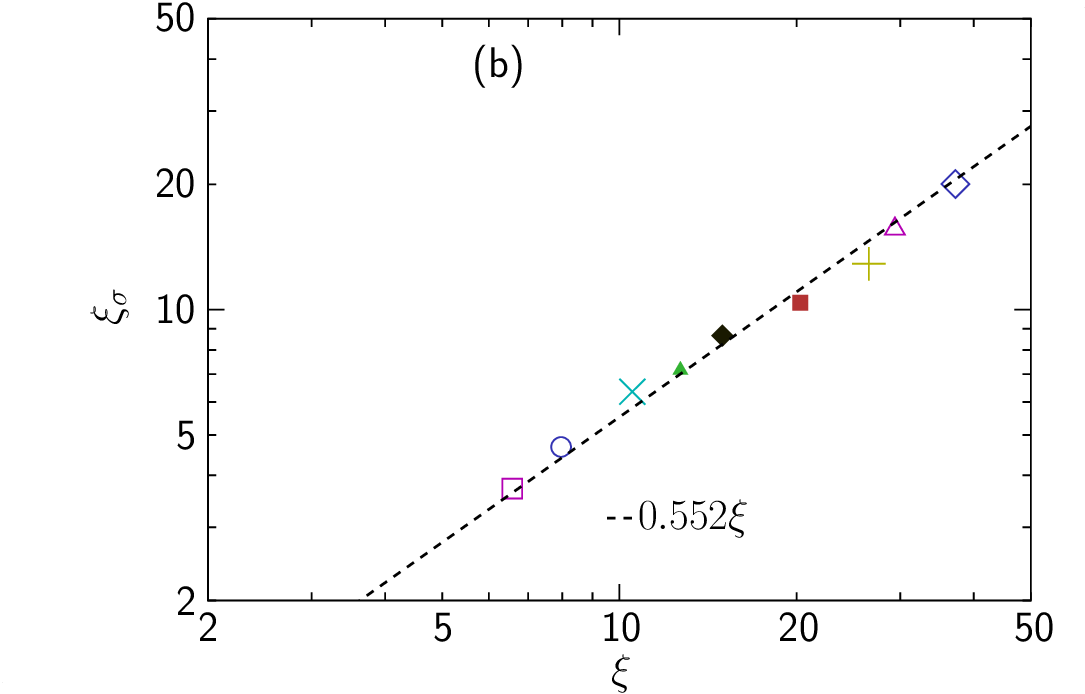}
  \caption{Comparisons of different determinations of the two length scales obtained at
    $\phi_J$ for different $\gdot$. Panel (a) focuses on the longer length scale and shows
    that $\ell_p$ and $\ell_\sigma$ are proportional. Panel (b) similarly shows that the
    shorter length scales $\xi$ from the velocity correlations and $\xi_\sigma$ from the
    shear stress correlations are proportional to a good approximation.  The data for
    panel (b) are for $\gdot=2\times10^{-8}$ through $10^{-5}$ but since $\ell_p$ cannot
    be reliably determined for $\gdot=2\times10^{-8}$, that point is missing in panel
    (a).}
  \label{fig:lengths_at_phiJ}
\end{figure}

\Figure{lengths_at_phiJ} shows comparisons of the length scales determined in different
ways and from different quantities. \Fig{lengths_at_phiJ}(a) shows $\ell_p$ from the
pressure correlations, $C_0(r)$, together with $\ell_\sigma$ from the shear stress
correlations, $K_0(r)$. It is clear that these lengths are propotional to a good
approxmation with $\ell_\sigma\approx 0.615\ell_p$. Similarly, \Fig{lengths_at_phiJ}(b)
shows $\xi_\sigma$ from $K_0(r)$ versus $\xi$ from the velocity correlations in
\REF{Olsson_Teitel:jam-xi-ell}. The data again suggest a proportionality, now with
$\xi_\sigma\approx 0.552\xi$. The conclusion is thus that $\ell_\sigma$ and $\ell_p$
behave the same and that $\xi$ and $\xi_\sigma$ similarly behave the same.

\subsection{Scaling of $\eta$ and the behavior of of $\eta_s$ in the hard disk limit}

% Figures from
% plo vareta-ellp-xi-again.plo
\begin{figure}
  \includegraphics[bb=51 324 532 540, width=7cm]{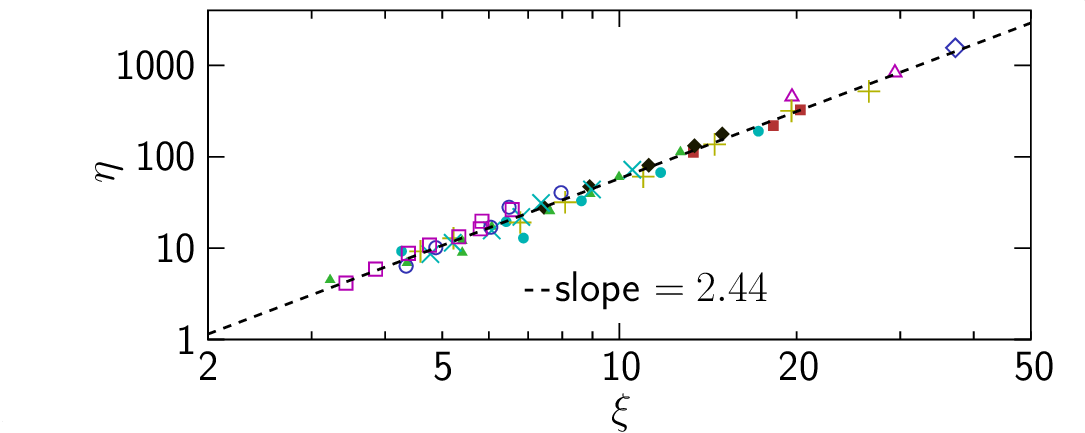}
  \caption{Scaling of the viscosity $\eta$. This is a demonstration that $\eta$ scales
    with $\xi$, similar to the scaling of $\eta_p$ with $\xi$ shown in
    \REF{Olsson_Teitel:jam-xi-ell}.}
  \label{fig:eta-xi}
\end{figure}

A finding in \REF{Olsson_Teitel:jam-xi-ell} was that $\eta_p$ scales with $\xi$ which led
to the conclusion that it is $\xi$ (and not $\ell$) that is the more important length
scale. We here focus on $\eta$, mainly because of the direct relation between shear stress
and dissipation, $\sigma=s$, (which holds when $\sigma$ and $s$ are from averages over
long runs). This also implies $\eta=\eta_s$. \Fig{eta-xi} shows that $\eta$ also scales
with $\xi$, though with a somewhat different slope. (For comparison the slope from
$\eta_p$ is $\beta/\nu\approx2.79$ for our new data and $\beta/\nu=2.68\pm0.08$ in
\REF{Olsson_Teitel:jam-xi-ell}). We attribute this difference to the bigger relative
corrections to scaling terms for $\eta$ than for $\eta_p$, which means that the values
from $\eta$ could be biased
\cite{Olsson_Teitel:gdot-scale,Olsson:jam-slow-fast}.

\begin{figure}
  % plo Diss-vars-xi-ellp.plo
  \includegraphics[bb=31 323 532 532, width=7cm]{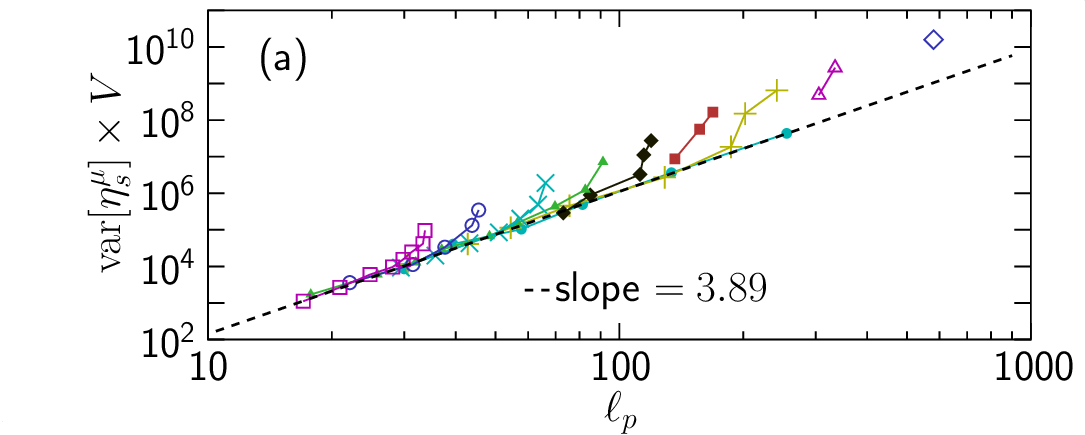}
  \includegraphics[bb=31 324 532 657, width=7cm]{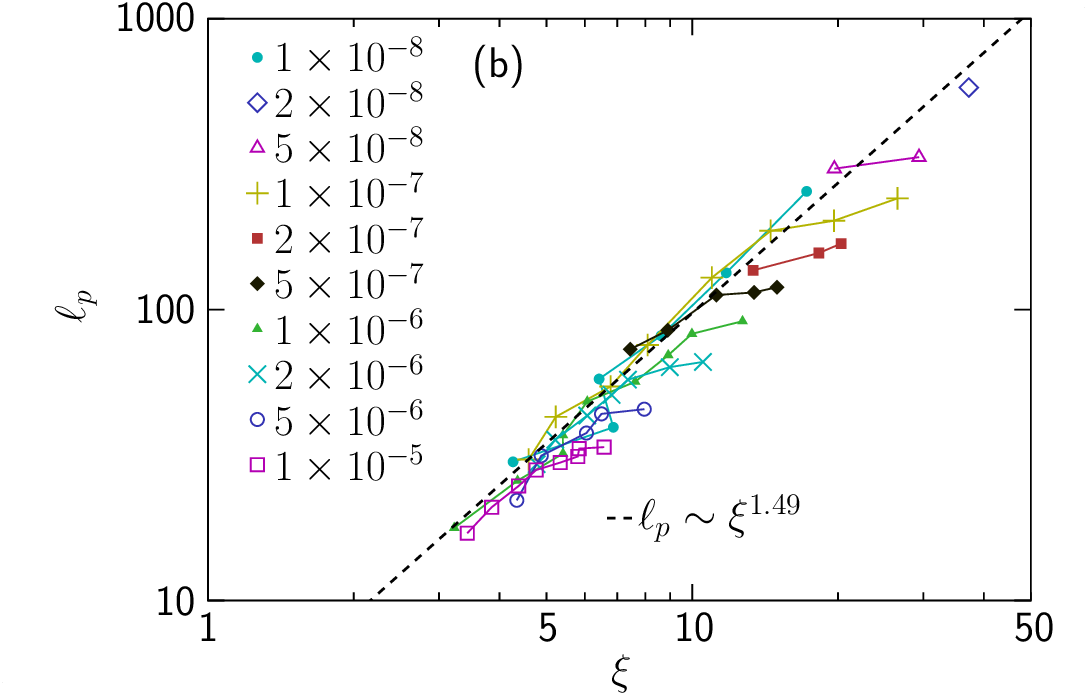}
  \caption{Fluctuations of $\eta_s^\mu$ and the hard disk limit. As shown in panel (a) the
    dissipation fluctuations do not scale with $\ell_p$ though the behavior in the hard
    disk limit is similar to $\eta$ which does scale with $\ell_p$. This finding is
    related to panel (b) where the dashed line, which is from fitting data close to the
    hard disk limit, shows that $\ell_p$ and $\xi$ are there directly related.}
  \label{fig:vars-ellp}
\end{figure}

\Fig{vareta-vars} shows that $\var{\eta_s^\mu}\times V$ collapse when plotted versus $\xi$
and, accordingly, the same data fail to collapse when plotted vs $\ell_p$ as in
\Fig{vars-ellp}(a). It is however interesting to note that the behavior for points that
are close to the hard disk limit is different. (We consider points to be in the hard disk
limit if they fulfill the criterion $\expt{\delta_{ij}}<10^{-5}$.) These points behave
essentially the same as $\var{\eta^\mu}$ in \Fig{vareta-vars}(a), with similar slopes,
4.09 and 3.89. The reason for this is that the energy stored in the particle contacts is
negligible close to the hard disk limit, which means the input energy and the dissipated
energy have to be equal for each configuration, $s^\mu=\sigma^\mu$, which then implies
that the respective fluctuations have to be equal.  We note that the power balance always
implies $s=\sigma$ (for averages over long runs), but since the energy stored in the
particle contacts is non-negligible away from the hard disk limit, power balance doesn't
dictate anything for the respective fluctuations, and from comparing \Fig{vareta-vars}(a)
with \Fig{vars-ellp}(a) we find that $\var{\eta^\mu}<\var{\eta_s^\mu}$, away from the hard
disk limit.

A related observation, shown in \Fig{vars-ellp}(b), is that $\ell_p$ and $\xi$ are
directly related to each other in the hard disk limit. Away from the hard disk limit there
is, however, no simple relation between these two lengths.

\subsection{Dissipation correlations}

\begin{figure}
  \includegraphics[width=7cm]{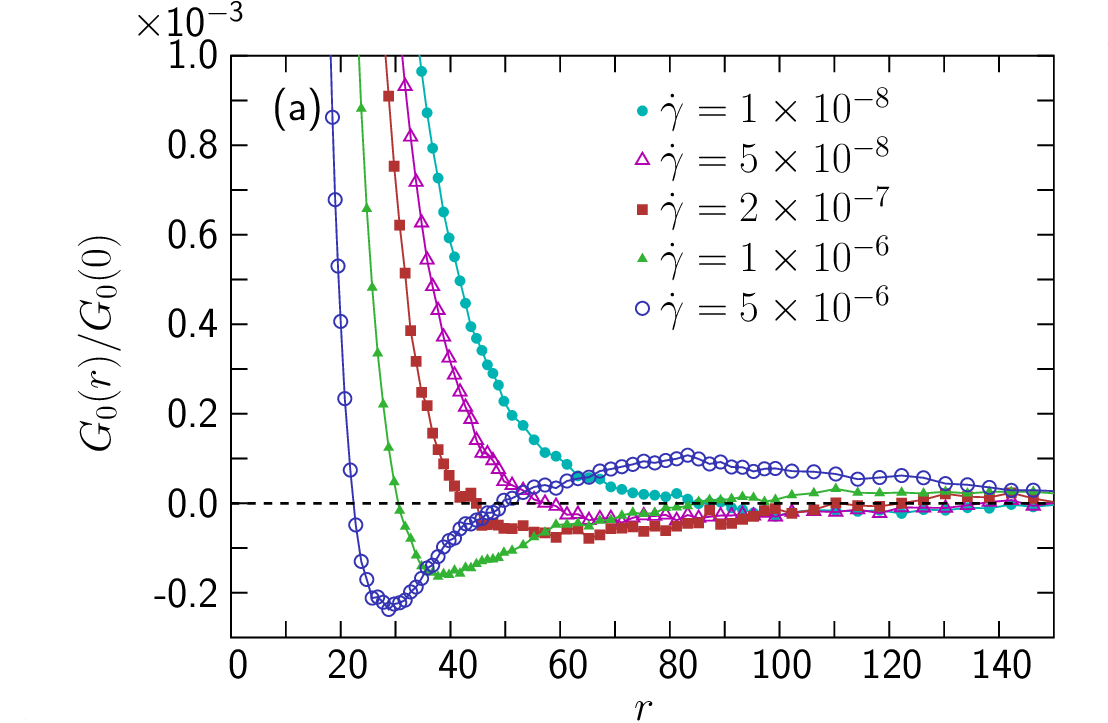}
  \includegraphics[width=7cm]{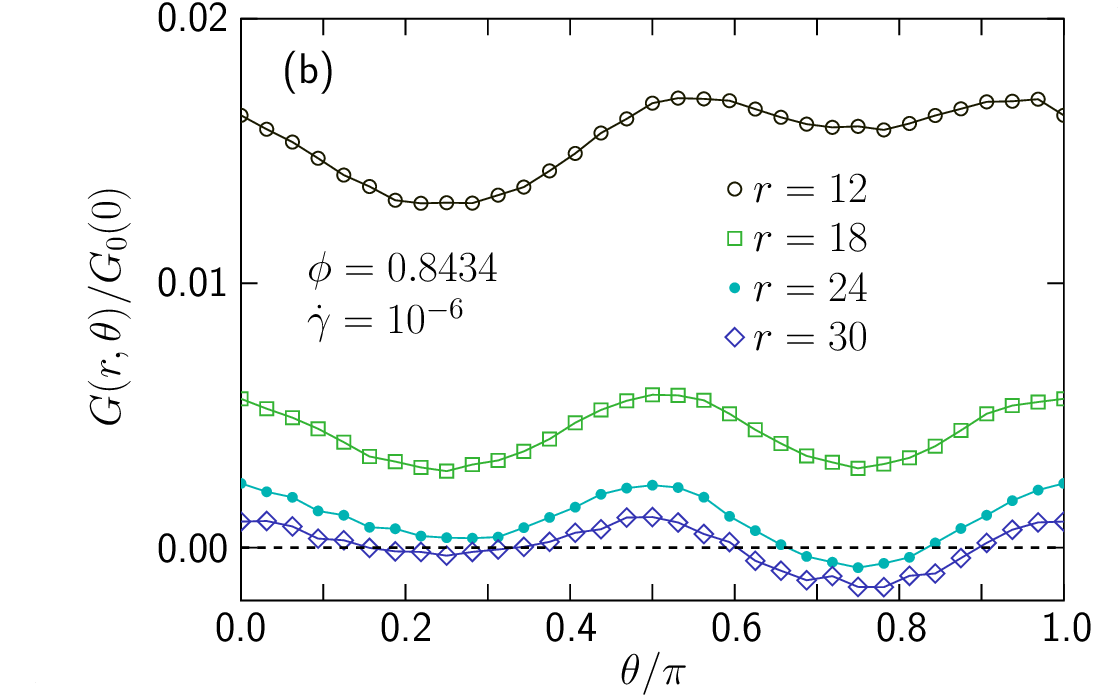}
  \caption{Dissipation correlations at $\phi\approx\phi_J$. Panel (a) shows the normalized
    $G_0(r)$ at $\phi\approx\phi_J$, and for a few different shear strain rates. Panel (b)
    shows the angular dependence of the dissipation correlations for different $r=12$
    through 30. A conclusion from the figure is that the negative correlations, which are
    clearly visible for $r=30$, are in the direction $\theta/\pi\approx 0.75$, which is
    the direction of the force chains.}
  \label{fig:G0.norm-r-lin}
\end{figure}

\Figure{G0.norm-r} shows that the angle averaged dissipation correlation, $G_0(r)$, at
$\phi\approx\phi_J$ and for different shear strain rates, decreases smoothly at small $r$,
but also that it eventually turns negative at large $r$. \Fig{G0.norm-r-lin} which gives
the data on a linear scale, shows that the correlation function goes down to a negative
minimum at a $\gdot$-dependent distance, then turns positive, and finally decays to
zero. It is possible to fit these functions to a sum of three different exponential
decays, with and without a factor $r^{-(d-2+\bar\eta)}$ (which would be the expected
behavior for a correlation function in critical phenomena), but the resulting behavior of
the length scales turn out to be quite different for different fitting attempts, which
means that it is difficult to arrive at any firm conclusions. We hope to be able to sort
this out in later works.

As a clue to the presence of negative correlations, \Fig{G0.norm-r-lin}(b) shows the
angular dependence of $G(r,\theta)$ at $\phi\approx\phi_J$ and $\gdot=10^{-6}$ for $r=12$
through 30. The biggest distance, $r=30$, is the approximate distance where the angular
average, $G_0(r)$, turns negative, and accordingly the open diamonds, which are
$G(r=30,\theta)$, fluctuate around zero in a way that suggests a vanishing average. There
is however a marked angular dependence which we believe is related to the shear stress
correlations in \Fig{Kang}, since the maxima of $K(r,\theta)$ which are at
$\theta/\pi\approx 0.25$, 0.75 coincide with the minima in $G(r=30,\theta)$. We believe
that there are two mechanisms behind $G(\rr)$, the first is a short range interaction due
to the fact that neighboring particles tend to have similar velocities and the second is a
long range effect that is mediated by the force chains that are visible in the shear
stress correlations. Our tentative explanation is that the effect of a big dissipation at
a certain point is to locally lower energy, pressure, and shear stress and that this
weakens the force chains, and thereby lowers the probability for a big dissipation along
the force chain. 

\subsection{Similarity of $\var\tp$ and $\var\tsigma$}
\label{sec:local-variance}

\begin{figure}
  \includegraphics[bb=20 319 532 680, width=7cm]{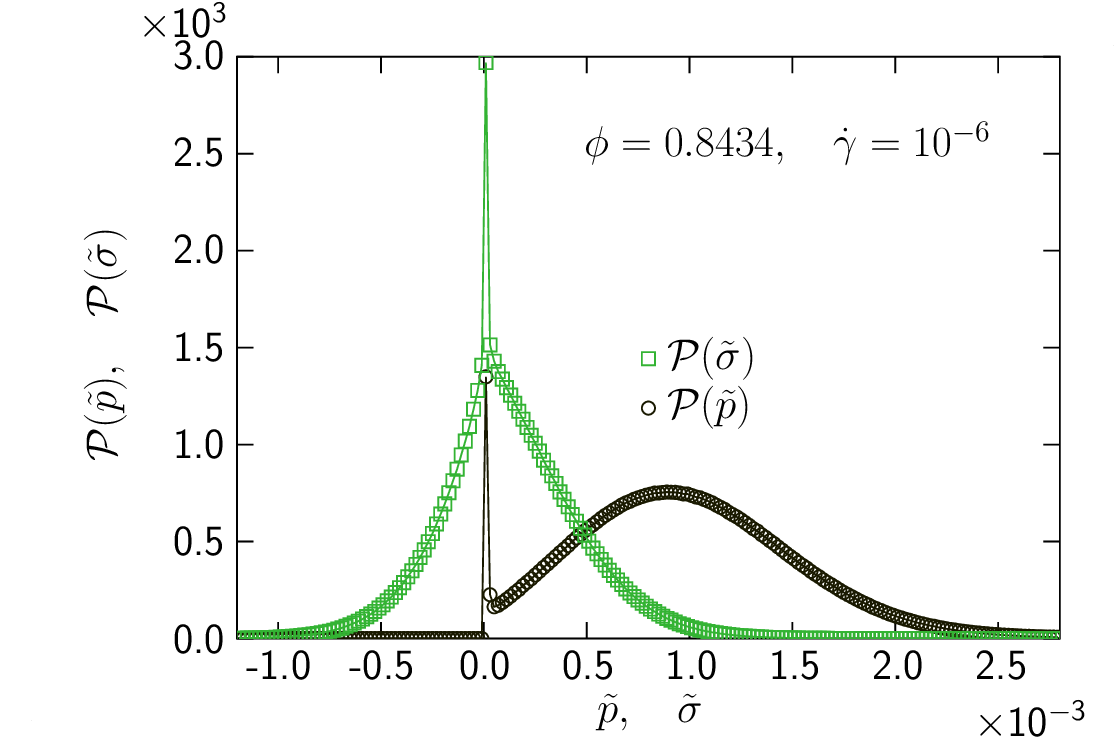}
  \caption{Distribution of $\tp$ and $\tsigma$. These distribution are shown to explain
    how it is possible for $\var\tp$ and $\var\tsigma$ to be very similar even though $p$
    and $\sigma$ differ by about an order of magnitude, $\sigma\approx0.1p$ (as found from
    comparing Figs.~\ref{fig:pecorr}(a) and \ref{fig:varsigma-gdot}. As the figure
    shows, the width of these distributions---and thereby $\var\tp$ and $\var\tsigma$---are
    quite similar, but since $\tsigma$ spreads around zero, whereas $\tp$ only takes
    positive values, the respective averages are very different.}
  \label{fig:voro-hist}
\end{figure}

We remarked above that most of the data related to the pressure in \Fig{pecorr}(a) and the
shear stress in \Fig{varsigma-gdot} may be understood from the approximate relation
$\sigma=0.1p$, but that an exception is the variance of local pressure and local shear
stress (open circles in both figures) which are rather similar; $\var\tsigma$ and
$\var\tp$ only differ by a factor of two. To see how this can be possible we turn to
\Fig{voro-hist} which shows the distributions $\P(\tp)$ and $\P(\tsigma)$. One then notes
that these distributions are very different in that $\tsigma$ takes on both positive and
negative values whereas $\tp$ is always positive. This then explains how it is possible
for the width of these distributions---and thereby $\var\tsigma$ and $\var\tp$---to be so
similar, even though the ``center of mass'', of the respective distributions and thus $p$,
$\sigma$, differ by about one order of magnitude.

In the discussion following \Fig{pecorr}(a) we noted that the strength of the correlation
is determined by comparing the global and local variances (solid and open circles in that
figure). When doing this comparison also for shear stress in \Fig{varsigma-gdot}(a) it
becomes clear that the shear stress correlation is considerably weaker than the pressure
correlation; we find $\var{\sigma^\mu}\times V/K_0(0)\approx 12.8$ to be compared to
$\approx 240$ from the pressure correlations, as discussed in the Letter. We note that
this is consistent with the fact that $K_0(r)$ decays faster than $C_0(r)$, which is
evident from a direct comparison of \Fig{K0-f100} with \Fig{pecorr}(c).